\documentclass[11pt,letterpaper]{article}
\usepackage[margin=1.04in,headheight=14pt]{geometry}
\usepackage[T1]{fontenc}
\usepackage{lmodern}
\usepackage{amsmath,amssymb,amsthm,mathtools,booktabs,microtype}
\usepackage{xcolor,graphicx,tikz}
\usetikzlibrary{arrows.meta,calc}
\usepackage{enumitem}
\usepackage[colorlinks=true,allcolors=blue!44!black]{hyperref}
\hypersetup{
  pdftitle={Deterministic Algorithms for Orthogonal Vectors via a Tradeoff Between Gate Count and Degree},
  pdfauthor={Zhihao Yao, Zhiwen Wang, and Sichao Liu}
}
\newtheorem{theorem}{Theorem}[section]
\newtheorem{lemma}[theorem]{Lemma}
\newtheorem{corollary}[theorem]{Corollary}
\newtheorem{proposition}[theorem]{Proposition}
\newcommand{\bit}{\log_2}
\newcommand{\cost}{\mathcal C}
\newcommand{\poly}{\operatorname{poly}}
\newcommand{\ec}{e_{\mathrm{cnt}}}
\newcommand{\ed}{e_{\mathrm{dec}}}
\newcommand{\dd}{\mathrm d}
\newcommand{\eps}{\varepsilon}
\newcommand{\priceCount}{0.3655}
\newcommand{\countPower}{1.347113}
\newcommand{\priceDec}{0.3034}
\newcommand{\decPower}{1.262480}

\newcommand{\bits}{\{0,1\}}
\newcommand{\clamp}{\operatorname{proj}_{[0,1]}}
\setlist{topsep=4pt,itemsep=2pt,parsep=0pt,leftmargin=1.8em}
\allowdisplaybreaks[1]
\title{Deterministic Algorithms for Orthogonal Vectors via a Tradeoff Between Gate Count and Degree}
\author{Zhihao Yao\\[2pt]\normalsize New Jersey Institute of Technology
  \and
  Zhiwen Wang\\[2pt]\normalsize New Jersey Institute of Technology
  \and
  Sichao Liu\\[2pt]\normalsize Independent Researcher}
\date{}
\begin{document}
\maketitle
\begin{abstract}
Two binary vectors are orthogonal if they never both have a one in the
same coordinate. We study the cost of counting such pairs across two
lists of $N$ vectors, or deciding whether there is at least one. Our
algorithm processes the coordinates in blocks. Each gate specifies which bit patterns it accepts from each
of the two lists. At each block, a vector sends a record to
every gate that accepts its current bit pattern.
Records that have followed the same gates and have the same remaining
bits can be merged. Bounding the resulting number of records requires
both the number of gates and the maximum number a vector can reach.
At dimension $d=\lceil1.5\log_2 N\rceil$, we obtain deterministic
time bounds of $O(N^{\countPower})$ for exact counting and
$O(N^{\decPower})$ for decision. We give the trade-off for other
dimensions and a deterministic construction that takes singly
exponential time in an explicit block length. For decision, we prove
a matching lower bound on the weighted cost of every rectangle cover
at balanced tilt.
\end{abstract}

\section{Introduction}
For integers $N,d\ge1$, let $X=(x_1,\ldots,x_N)$ and
$Y=(y_1,\ldots,y_N)$ be two lists of vectors in $\bits^d$,
which we call the left and right lists, respectively.
Both lists are given in full and may contain repeated vectors.
We want to count the pairs of indices $(i,j)$ for which
$x_i$ and $y_j$ are orthogonal, that is, compute
\[
 \sum_{i=1}^N\sum_{j=1}^N {\bf 1}\{\langle x_i,y_j\rangle=0\},
\]
or just decide whether this sum is positive.

We divide each vector into consecutive groups of $K$ bits,
called \emph{blocks}, using the same coordinate positions
for all vectors in both lists. If the last block contains
fewer than $K$ bits, we pad it with zeros.
We use the term \emph{mask} for a bit string representing
either an entire vector or a block of coordinates. We identify
each mask with the set of positions containing ones. For example,
$101$ represents $\{1,3\}$ and $010$ represents $\{2\}$.
Two vectors are orthogonal exactly when their corresponding
sets are disjoint. Thus $101$ and $010$ are orthogonal,
whereas $101$ and $001$ share a one in the last position.

One algorithm tabulates the multiplicity of each mask in $Y$ and
computes, for each subset $S$ of coordinate positions, the sum of the multiplicities of all masks contained in $S$. Looking up
the complement of each $x_i$ gives time $O^*(N+2^d)$. The $2^d$
table is inexpensive at small dimensions and quickly becomes the
dominant cost as $d$ grows.

The other approach groups compatible pairs rather than tabulating all
masks. A \emph{rectangle} consists of a set of left masks and a set of
right masks, with every cross pair disjoint. We use a gate to represent
one rectangle. Each input sends its multiplicity to the gates that
contain it on its side. At a gate, multiplying the left and right
totals counts the index pairs that meet there. To count every pair
once, the rectangles must partition the disjoint pairs. To decide
whether a pair exists, the rectangles can overlap.
The \emph{degree} of a vector is the number of gates it reaches.
Alman and Li~\cite{AL} use bounds on the maximum degree on each
side to speed up both counting and decision. For counting, Ye~\cite{Ye}
obtains a faster algorithm with a partition of smaller maximum degree.

In a tensor product, the degrees multiply.
For example, the decision algorithm of
Nederlof and W\k{e}grzycki~\cite[Lemma~6.5 and Algorithm~4]{NW}
enumerates the possible gate sequences separately for each retained
vector, choosing one gate per block.

This raises a question: Can different vectors share work before these sequences are complete?
After any block, two records on the same side have identical
continuations if they agree on the sequence of gates chosen so far
and on the remaining bits. We merge such records by adding their
multiplicities before processing the next block.
This gives two ways to bound the work in a round. One counts
extensions of the original input vectors. The other counts possible
pairs of an address and a suffix. We interpolate between these
bounds with a parameter $\theta$, which we call the price of a gate.
A higher price favors decompositions with fewer gates, even when
some vectors reach more of them. The other choice is how much weight
to put on the left and right degrees. We adjust that balance as we
process blocks, since a decomposition can be cheap on one side but
expensive on the other.

Section~\ref{sec:bounds} states the time bound and shows how to read
its numerical consequences. Section~\ref{sec:prefix} works through a
merge and explains how the left and right weights change. The next two
sections construct the block tables for counting and decision.
Section~\ref{sec:uniform} accounts for building those tables and
choosing the parameters on the input.

\noindent\textbf{Open-source artifact.}
The Python code, Lean proofs, numerical certificates, and reproduction
scripts are available under the MIT license at
\url{https://doi.org/10.5281/zenodo.25166152}~\cite{artifact}.

\section{Running-time bounds}\label{sec:bounds}
The bounds have an input-reading term and a term for processing the
records. The latter has the form $N^{1-\theta}2^{d e(\theta)}$
before the overhead for finite blocks. The rate $e(\theta)$ measures
the weighted cost of the rectangles per coordinate,
on a logarithmic scale. Counting and decision use different rates
because a cover can reuse a pair while a partition cannot.

For $0\le\theta<1$ define
$\ec(\theta)=\bit R_\theta$, where $R_\theta>1$ solves
\begin{equation}\label{eq:root}
 R_\theta=\int_{R_\theta}^{\infty}
  \left[(1-y^{-2/(1+\theta)})^{\theta-1}-1\right]\,\dd y.
\end{equation}
Existence and uniqueness follow from Appendix~\ref{app:rec}.
For decision put
\begin{equation}\label{eq:dec}
 \ed(\theta)=\frac{1+\theta}{2}
  -\frac{1-\theta}{2}\bit\!\left(2-2^{-(1+\theta)/(1-\theta)}\right).
\end{equation}
Both functions extend continuously to the value $1$ at $\theta=1$.
For exact counting, set $e=e_{\mathrm{cnt}}$, and for decision,
set $e=e_{\mathrm{dec}}$. At a fixed price $\theta$, the rate
$e(\theta)$ is the base-$2$ logarithm of the weighted cost factor
per coordinate. The corresponding factor for $d$ coordinates is
$2^{d\,e(\theta)}$.
We define
\[
  \mathcal{B}_e(N,d)
  = \min_{0\leq\theta\leq1} N^{1-\theta}2^{d\,e(\theta)}.
\]

The algorithm tries a finite set of prices and builds its own block
tables. The next theorem bounds its time and space in terms of
$\mathcal{B}_e(N,d)$.

\begin{theorem}\label{thm:main}
There is a deterministic algorithm that, given two explicit lists
of $N$ vectors in $\{0,1\}^d$, can either count the orthogonal index
pairs across the two lists or decide whether such a pair exists.

For the chosen task, set $e=e_{\mathrm{cnt}}$ for counting and
$e=e_{\mathrm{dec}}$ for decision. Both the running time in bit
operations and the space usage in bits are at most
\[
 \poly(d+\bit(N+1))\left(
 N+2^{O(d^{3/4}\sqrt{\log(d+2)})}\,\mathcal B_e(N,d)
 \right).
\]
The algorithm builds its own block tables within these bounds.
\end{theorem}

For any fixed rational $0<\theta<1$ and fixed $\delta>0$, a simpler
choice of constant block size gives
$O^*_{\theta,\delta}(N+N^{1-\theta}2^{d(e(\theta)+\delta)})$.
Here $O^*$ suppresses factors polynomial in $d+\bit(N+1)$.
Section~\ref{sec:uniform} gives the parameter dependence.

When $d=\lceil c\bit N\rceil$ for a fixed $c>0$, we may also scan all
pairs. The resulting exponent on $N$, up to $o(1)$, is
\begin{equation}\label{eq:power}
 \min\left\{2,\ \max\left\{1,\ \min_{0\le\theta\le1}
     (1-\theta+c e(\theta))\right\}\right\}.
\end{equation}
To illustrate \eqref{eq:power}, take $c=3/2$, so that
$d=\lceil 1.5\log_2 N\rceil$. Appendix~\ref{app:numbers} gives
$\ec(\priceCount)<0.4750753305$ and $\ed(\priceDec)<0.3772530683$.
Substituting these rates into $1-\theta+\tfrac32 e(\theta)$ gives
exponents strictly below $\countPower$ for counting and $\decPower$
for decision. The gaps absorb the $N^{o(1)}$ overhead in
Theorem~\ref{thm:main} for sufficiently large $N$, giving running
times of $O(N^{\countPower})$ and $O(N^{\decPower})$, respectively.
At this dimension the bounds also give $O(N\,1.1741^d)$ for counting
and $O(N\,1.1290^d)$ for decision.

Table~\ref{tab:rates} compares two ways of choosing the price for
the example above and for several other values of $c$.

In each row $c$ fixes the dimension relative to $\log_2 N$. The endpoint
column takes the better of the degree-only bound ($\theta=0$) and the
dense subset transform ($\theta=1$) at these dimensions. The next two
columns show one rational price between the endpoints and the exponent
it certifies. For instance, at $c=1.50$ the counting comparison is
between $1.393972$ at the better endpoint and $\countPower$ at price
$\priceCount$. The reported exponents come from running-time bounds.

\begin{table}[!ht]
\centering
\begin{tabular}{@{}r rrr rrr@{}}
\toprule
& \multicolumn{3}{c}{Exact counting} & \multicolumn{3}{c}{Decision}\\
\cmidrule(lr){2-4}\cmidrule(l){5-7}
$c$ & Endpoints & $\theta$ & Upper bound & Endpoints & $\theta$ & Upper bound\\
\midrule
1.25 & 1.250000 & 0.6357 & 1.205569 & 1.250000 & 0.4746 & 1.153777\\
1.35 & 1.350000 & 0.5179 & 1.268186 & 1.280150 & 0.3996 & 1.201051\\
1.50 & 1.393972 & \priceCount & \countPower & 1.311278 & \priceDec & \decPower\\
1.75 & 1.459634 & 0.1624 & 1.449047 & 1.363157 & 0.1717 & 1.345961\\
2.00 & 1.525296 & 0.0064 & 1.525278 & 1.415037 & 0.0648 & 1.412370\\
\bottomrule
\end{tabular}

\caption{Exponents on $N$ for $d=\lceil c\bit N\rceil$. Each endpoint
column uses $\min\{c,1+c e(0)\}$, rounded down. The last column of each
group rounds the bound at the indicated price up. The prices are rational
witnesses, so the comparisons do not require a numerical minimizer.}
\label{tab:rates}
\end{table}
The next corollary extends the comparison in Table~\ref{tab:rates}
by giving the exact range of $c$ for which an interior price
improves on both endpoint bounds.

\begin{corollary}\label{cor:threshold}
The minimum in \eqref{eq:power} over $\theta$ is strictly smaller
than both endpoint values exactly for $1<c<\frac{1}{e'_+(0)}$. For counting and
decision these upper cutoffs are, respectively,
\[
 2.0117188178666\ldots,\qquad
 \frac{1}{\,2/3-\bit(2/\sqrt 3)\,}=2.1779473736\ldots .
\]
\end{corollary}
We prove strict convexity and compute the endpoint derivatives in
Section~\ref{sec:decision} and Appendix~\ref{app:threshold}.
The cutoffs describe this particular optimization over a common price.
For large $c$ the optimizer is zero. In particular, we do not obtain an
$\eps>0$ for which the time is $O_c(N^{2-\eps})$ for every fixed $c$.
In fact $e(0)>0$, so $1+c e(0)$ eventually exceeds two.
The multiplicative constant could depend on $c$, but the saving
$\eps$ would have to be independent of $c$. For the connection between
the Orthogonal Vectors Conjecture and circuit lower bounds, see
Williams~\cite{Williams24}.

\section{Relation to earlier algorithms}
Alman and Li~\cite[Corollary 6.3, Section 7 and Appendix C]{AL} obtained
the degree bases $2^{1/3}$ for counting and $2/\sqrt3$ for decision.
The latter is optimal for covers measured by maximum degree.
Appendix~\ref{app:baselines} recovers their two bounds.
Ye's analysis of signed circuits~\cite{YeQ} lowered the counting
exponent per coordinate to below $0.319866$. His later superset
construction~\cite[Theorem 7.7 and Corollary 7.9]{Ye} gives the degree
base $D$ defined by $D\tanh D=1$. We recover $\ec(0)=\bit D$ by
integrating $1/(y^2-1)$ in \eqref{eq:root}. Equation~\eqref{eq:dec}
gives $\ed(0)=\bit(2/\sqrt3)$. Table~\ref{tab:rates} compares with
these limiting exponents, before rounding the bases.

Nederlof and W\k{e}grzycki~\cite[Lemma 6.5 and Algorithm 4]{NW}
already use the number of rectangles to control space. Their evaluation
enumerates a Cartesian product of block labels for each retained input.
We bound the number of records after each block. This gives the number
of rectangles a role in the time bound. The counting proof builds on
Ye's colored partitions and superset recursion~\cite[Sections 5 and 7]{Ye}.
For the two degrees we retain the option of changing their relative
weight along a path. We keep a separate weight $\theta$ on the number
of gates.

For large fixed $c$, Chan and Williams~\cite[Theorem 1.3]{CW} give
deterministic counting in $N^{2-1/O(\log c)}$ time. The implicit
constant in that expression does not give the comparisons at small $c$
in Table~\ref{tab:rates}. Their single-list formulation accommodates two
lists by adding two marker bits, one for each side. If distinct masks
are required, append an index in a separate set of positions for each
side, leaving the other side zero there. These changes preserve every
cross-list test and add $O(\log N)$ coordinates.

\section{Evaluating a sequence of blocks}\label{sec:prefix}

We divide each vector into blocks of $K$ bits. If the last
block contains fewer than $K$ bits, we pad it with zeros. Think of a tree whose root holds both input lists.
Each edge chooses a gate for the next block. At a node we can discard
all the processed bits, since the path already records their contribution. The \emph{address} is the sequence of gate IDs already chosen, one
per processed block. A record keeps that address, the remaining bits,
and a count. The address tells us where the two sides might eventually
meet. The suffix tells us which gate choices are still available.
We therefore merge two records only if both parts agree.

Several gates may be grouped into a \emph{color}, which is just a
label shared by gates treated together in the analysis. The sequence
of colors determines a number $t_i$ before block $i$. This
\emph{tilt} specifies how much weight to give the left degree when
choosing the next decomposition. The two sides use the same rule, so
matching addresses always choose the same next table.

\subsection{An example}
Consider the two-bit partition of Alman and Li~\cite[Corollary 6.3]{AL}.
Write $*$ for the four masks. The gates are
\[
\begin{array}{ll}
g_0=*\times\{00\}, & g_1=\{00\}\times\{01,10,11\},\\
g_2=\{01\}\times\{10\}, & g_3=\{10\}\times\{01\}.
\end{array}
\]
Color $g_0,g_2$ alike and call the color $z_+$. Give the other two
gates color $z_-$. In $z_+$ a left mask reaches at most two gates and a
right mask at most one. The maxima for $z_-$ are one and two.

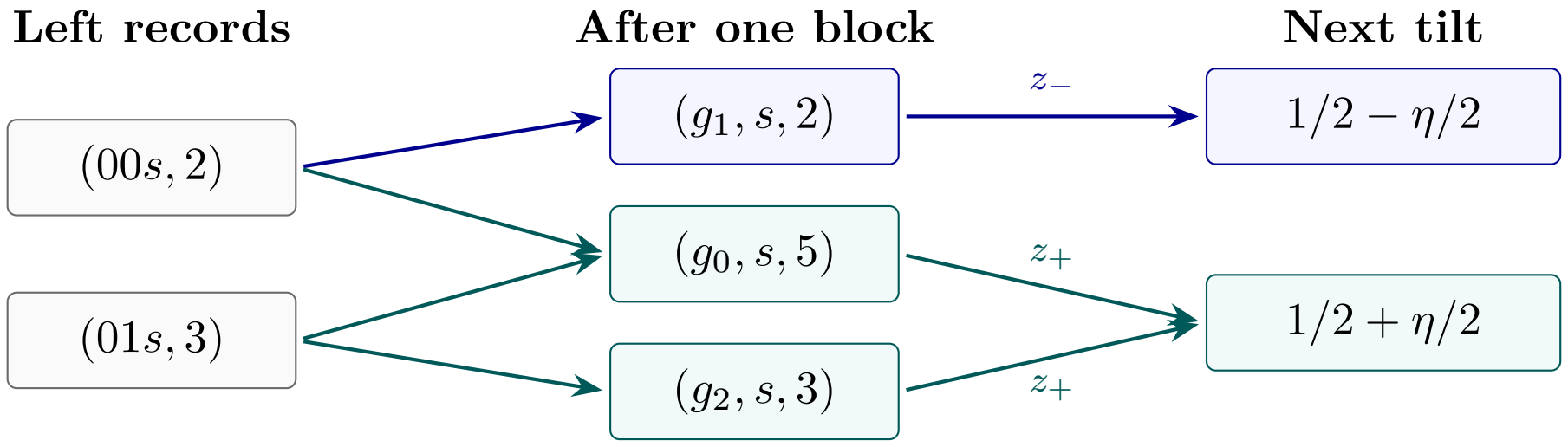
\begin{figure}[!ht]
\centering
\begin{tikzpicture}[font=\small,>=Stealth,
  item/.style={draw=black!58, rounded corners=2pt,fill=black!2,minimum width=22mm,minimum height=7.3mm},
  a/.style={draw=teal!70!black,fill=teal!5},
  b/.style={draw=blue!56!black,fill=blue!4},
  route/.style={->,line width=.8pt,shorten >=1.5pt,shorten <=1.5pt}]
\node[font=\small\bfseries] at (0,1.74) {Left records};
\node[font=\small\bfseries] at (4.6,1.74) {After one block};
\node[font=\small\bfseries] at (9.4,1.74) {Next tilt};
\node[item] (x) at (0,.66) {$(00s,2)$};
\node[item] (y) at (0,-.66) {$(01s,3)$};
\node[item,b] (g1) at (4.6,1.05) {$(g_1,s,2)$};
\node[item,a] (g0) at (4.6,0) {$(g_0,s,5)$};
\node[item,a] (g2) at (4.6,-1.05) {$(g_2,s,3)$};
\draw[route,blue!56!black] (x.east) -- (g1.west);
\draw[route,teal!70!black] (x.east) -- (g0.west);
\draw[route,teal!70!black] (y.east) -- (g0.west);
\draw[route,teal!70!black] (y.east) -- (g2.west);
\node[item,b,minimum width=27mm] (b1) at (9.4,1.05) {$1/2-\eta/2$};
\node[item,a,minimum width=27mm] (a1) at (9.4,-.525) {$1/2+\eta/2$};
\draw[route,blue!56!black] (g1.east) -- node[above,font=\scriptsize] {$z_-$} (b1.west);
\draw[route,teal!70!black] (g0.east) -- node[above,font=\scriptsize] {$z_+$} (a1.west);
\draw[route,teal!70!black] (g2.east) -- node[below,font=\scriptsize] {$z_+$} (a1.west);
\end{tikzpicture}
\caption{Two distinct prefixes reach $g_0$ with the same suffix $s$.
The next block processes their combined weight $2+3=5$ once.
Gates $g_0$ and $g_2$ use the same next tilt but their records stay
separate. The initial tilt is $1/2$, and the step size is
$\eta$, where $0<\eta\le1$.}
\label{fig:merge}
\end{figure}

Suppose the left list contains two copies of $00s$ and three of $01s$
for a common suffix $s$. Of the four gates, only $g_0$ receives both records
(Figure~\ref{fig:merge}). On a path of color $z_+$ we give greater
weight to the left degree when selecting the next block. On a path
of color $z_-$ we give greater weight to the right degree. With step size $\eta$, the two changes to the initial tilt $1/2$
are $+\eta/2$ and $-\eta/2$. They depend only on the two degree
maxima for the color, which both sides know. For example, if we
reuse the partition, a path with colors $z_+,z_-$ returns to $1/2$.

\subsection{The local cost}
For each block of $K$ coordinates, we construct a
\emph{block table} consisting of nonempty rectangles
$L_g\times R_g$ that cover exactly the disjoint pairs
in $\bits^K\times\bits^K$. For counting,
these rectangles must partition the disjoint pairs. For decision,
overlaps are allowed. Each gate $g$ has a color $z$. Let $M_z$ count
the gates of color $z$, and put
\[
 D_{Lz}=\max_x|\{g:\operatorname{color}(g)=z,\ x\in L_g\}|,\qquad
 D_{Rz}=\max_y|\{g:\operatorname{color}(g)=z,\ y\in R_g\}|.
\]
We discard empty colors. We also discard any gate whose pairs are all
covered by earlier gates. The remaining family has at most $3^K$ gates,
one for each possible new disjoint pair. For a tilt $\tau\in[0,1]$ let
\begin{equation}\label{eq:cost}
 a=(1-\theta)\tau,\qquad b=(1-\theta)(1-\tau),\qquad
 \cost_{\tau,\theta}=\sum_z D_{Lz}^{a}D_{Rz}^{b} M_z^\theta .
\end{equation}
Since each remaining color $z$ contains at least one
nonempty rectangle, $D_{Lz}$, $D_{Rz}$, and $M_z$ are
all at least one. At $\theta=0$ the expression is the
colored volume used by Ye~\cite[Section 5]{Ye}. The additional factor
$M_z^\theta$ will account for merging.

\subsection{The record bound}
For an integer $J\ge2$, we assign a block table to each
point on the tilt grid $\mathcal T_J=\{0,1/J,\ldots,1\}$.
To process a record with current tilt $t_i$, we use the
table associated with the nearest grid point $\tau_i$,
breaking ties in favor of the larger value. After
passing through a gate of color $z_i$, write
\[
 \ell_i=K^{-1}\bit D_{L z_i},\quad
 r_i=K^{-1}\bit D_{R z_i},\qquad
 \bar\ell_i=\frac{\lceil KJ\ell_i\rceil}{KJ},\quad
 \bar r_i=\frac{\lceil KJr_i\rceil}{KJ}.
\]
For a fixed color path the choice of each table is determined
inductively, so these quantities are common to all addresses with
that path. Starting at $t_1=1/2$,
apply the projected update
\begin{equation}\label{eq:update}
 t_{i+1}=\clamp\big(t_i+\eta(\bar\ell_i-\bar r_i)\big),
 \qquad \eta=1/J .
\end{equation}

We process the two input lists independently. For each list,
we first sort the vectors and combine identical vectors into
a single record whose multiplicity equals the number of
occurrences. Each record initially has an empty address and
the entire vector as its unprocessed suffix.

In each round, the next block of a record's suffix determines
which gates it reaches in the selected block table. For each
such gate, we create a copy of the record, append the gate ID
to its address, and remove the processed block from its suffix.
We then sort the resulting records by address and suffix,
merging records that agree on both by adding their multiplicities.

Once all blocks have been processed, every suffix is empty,
and each list contains at most one record per address.
To count orthogonal pairs, we multiply the two multiplicities
at each address common to both lists and sum these products.
For decision, we can replace every positive multiplicity by
one throughout the computation and simply test whether the
two lists share a final address.
The question is whether the merge loses information needed at the
final join. The invariant below counts input positions, rather than
distinct vectors, so it also accounts for repeated inputs.

\begin{lemma}\label{lem:correct}
Suppose that, at each address, both sides use the same table for
the next block and that the rectangles in that table cover exactly
the disjoint pairs of masks in the block.

If every table is a partition of the disjoint pairs, the counting
evaluator returns the number of orthogonal index pairs across the two
input lists. If every table is a cover of the disjoint pairs, the
decision evaluator returns true exactly when an orthogonal index pair
exists.
\end{lemma}

\begin{proof}
Let $B=\lceil d/K\rceil$ be the number of blocks after padding.
Padding with zeros preserves orthogonality. We count input positions
separately, even when they contain identical vectors.

An input index follows an address $\gamma=(g_1,\ldots,g_j)$ if its
$i$th block belongs to the side of $g_i$ corresponding to its list,
for every $1\leq i\leq j$. Here $g_i$ is a gate in the table selected
at the prefix $(g_1,\ldots,g_{i-1})$.

\emph{Record invariant.}
In counting mode, after round $j$ the multiplicity at a key $(\gamma,s)$ on either side
equals the number of input indices on that side that follow $\gamma$
and have remaining suffix $s$. An absent key has multiplicity zero.

At round zero, every index follows the empty address and has its full
padded vector as its suffix. Grouping duplicate vectors gives the
claimed multiplicities. Now suppose the invariant holds after round
$j<B$. Consider a new key $(\gamma g,s')$, where $\gamma g$ denotes
the address obtained by appending $g$ to $\gamma$. An index contributes
to this key exactly when it follows $\gamma$, its next block is
incident to $g$ on its side, and deleting that block leaves $s'$.
Each such index belonged to exactly one parent key: its parent
address is $\gamma$ and its old suffix is fixed by the input.
It is sent to $g$ once. Thus adding contributions at equal new keys
counts precisely the indices described by the invariant. In decision
mode, replacing addition by Boolean OR gives the corresponding
presence invariant.

\emph{Common final addresses.}
Fix a left index and a right index. If they follow a common address
of length $B$, then their blocks belong to a common rectangle at
each round. Every rectangle contains only disjoint block pairs.
Their full vectors are therefore orthogonal, since their inner
product is the sum of the block inner products.

Conversely, if the vectors are orthogonal, every pair of corresponding
blocks is disjoint. The two indices start at the empty address.
Whenever they follow a common address of length $j<B$, they use the
same next table. Its cover property gives a gate that contains their
next blocks on the two respective sides, allowing them to extend
the common address. Repeating this step gives a common address of
length $B$. If each table is a partition, each extension is unique.
Induction from the empty address then gives exactly one common final
address.

\emph{Final join.}
After round $B$ all suffixes are empty. For a final address $\gamma$,
let $m_L(\gamma)$ and $m_R(\gamma)$ be the multiplicities on the two
sides. Their product counts the left--right index pairs that follow
$\gamma$. In counting mode, each orthogonal pair contributes to
exactly one term of
\[
  \sum_{\gamma} m_L(\gamma)m_R(\gamma),
\]
and every pair in the sum is orthogonal. In decision mode, both sides
have an occupied record at the same final address exactly when some
orthogonal index pair exists.
\end{proof}

Correctness does not bound the size of the tables of records. The next
lemma bounds them at every round. It combines the extension count
from the original inputs with the count of distinct address--suffix
keys, then sums over all color paths.
\begin{lemma}\label{lem:prefix}
Fix a block length $K$, an integer $J\geq 2$, and a price
$\theta\in[0,1]$. Suppose that the block table chosen for each
$\tau\in\mathcal T_J$ satisfies $\cost_{\tau,\theta}\leq 2^{Kw}$ for a common
$w\geq\theta$. Let $B=\lceil d/K\rceil$ and $d'=BK$.

For every $j\in\{0,\ldots,B\}$, the number of distinct keys on each
side after merging in round $j$ is at most
\begin{equation}\label{eq:records}
 2^{KJ/2} N^{1-\theta}2^{\theta(d'-jK)}
 2^{jK(w+17/(2J))}.
\end{equation}
Round zero denotes the initial state after duplicate input vectors
have been merged.
\end{lemma}
\begin{proof}
Fix a path of colors $z_1,\ldots,z_j$. The sequence of local tables
on this path is fixed even if the gate IDs differ. On side
$s\in\{L,R\}$ the number of keys for the path is at most
\begin{equation}\label{eq:two}
 \min\left\{N\prod_{i=1}^jD_{s z_i},\
       2^{d'-jK}\prod_{i=1}^j M_{z_i}\right\}.
\end{equation}
The first term counts all extensions before any mergers. The second
counts all possible addresses and suffixes. Bound the minimum by the
first term to power $1-\theta$ times the second to power $\theta$.

For either comparator $t=0,1$, projection cannot increase the distance
to $t$. Expanding the squared distance in \eqref{eq:update} and summing
along the path gives
\[
 \sum_{i\le j}(t-t_i)(\bar\ell_i-\bar r_i)
 \le \frac{1}{2\eta}+\frac{\eta}{2}
       \sum_{i\le j}(\bar\ell_i-\bar r_i)^2 .
\]
The normalized log degrees lie in $[0,2]$, so the rounded differences
have absolute value at most three. Replacing $t_i$ by $\tau_i$ costs
at most $3/J$ per step. The rounded comparator dominates the true one,
and the rounded weighted average exceeds the true average by at most
$1/J$. Therefore
\[
 \max\Big\{\sum_{i\le j}\ell_i,\sum_{i\le j} r_i\Big\}
 \le \sum_{i\le j}(\tau_i\ell_i+(1-\tau_i)r_i)+J/2+17j/(2J).
\]
After substitution in the geometric bound for \eqref{eq:two}, the
remaining path weight is a product of summands of \eqref{eq:cost}.
At every node the sum of the next factors is at most $2^{Kw}$.
Induction bounds the sum of path weights by $2^{jKw}$. This proves
\eqref{eq:records}, including for prefixes of paths that die out.
\end{proof}

Before the next sort at most $3^K$ records are emitted per stored
key. As $w\ge\theta$, the bound in \eqref{eq:records} is largest at
$j=B$. Only occupied keys need to be visited. This point is important
when most potential addresses have no entries on either side.

\section{Partitions for exact counting}\label{sec:count}
We now construct the local tables required by Lemma~\ref{lem:prefix}.
A local table for a $K$-bit block specifies a family of nonempty
rectangles $L_g\times R_g$ that together cover exactly the disjoint
pairs in $\{0,1\}^K\times\{0,1\}^K$. For each mask, the table lists
the gates it can enter on its side.
Counting requires a partition, and we build it by copying
smaller partitions onto subsets of coordinates. Within each weight
layer, we assign each right mask to a unique owner among the subsets
that contain it. The symmetric construction reverses the roles of
the two sides. The copies give different gate IDs, so the
construction must pay for them even when two copies use the same
smaller partition. The theorem bounds this cost for both tasks. This
section gives the counting construction, and Section~\ref{sec:decision}
explains the corresponding cover.

Let $\widehat{\cost}_{\tau,\theta}$ be the sum in \eqref{eq:cost}
with each nonzero term rounded up to the nearest multiple of $1/8$.

\begin{theorem}\label{thm:block}
Let $m\geq 2$ be an integer and set $K=m^2$. Fix rational parameters
$0<\theta<1$ and $\tau\in[0,1]$. A deterministic algorithm builds
a table for one $K$-bit block, giving a partition for exact counting or
a cover for decision. For the chosen task, the table satisfies
\begin{equation}\label{eq:block}
 \bit\widehat{\cost}_{\tau,\theta}
 \le K e(\theta)+m[10\bit(K+1)+8].
\end{equation}
If $T$ is a common denominator of $a$, $b$, and $\theta$, building
the table takes at most $2^{O(K)}\poly(T,K)$ bit operations and
uses at most that many bits of space.
\end{theorem}

The second term of \eqref{eq:block} is a finite-block loss. Dividing
by $K$ gives the extra cost per coordinate. To keep that loss at most
$\xi$ for $0<\xi\le1$, one sufficient choice is
\begin{equation}\label{eq:blocksize}
 M=\lceil64/\xi\rceil,\quad L=\lceil\bit M\rceil,\quad
 m=ML,\qquad K=m^2 .
\end{equation}
Indeed $M\le 2^L$ and $L<2^L$ give $K+1\le 2^{4L}$.
Hence $10\bit(K+1)+8\le40L+8\le64L\le m\xi$. This gives
$K^{-1}\bit\widehat{\cost}\le e(\theta)+\xi$. For example,
$\xi=0.01$ gives $K=6\,922\,240\,000$. The estimate suffices for an
asymptotic bound but is too large for practical use.

\subsection{The charge for one step}
We describe costs in natural logarithms in this section and in the
appendices. Write $h(u)=-u\ln u-(1-u)\ln(1-u)$ and
$H(v,u)=v h(u/v)$ with continuous endpoint values.
Split an $n$-bit block by the input weights $pn,qn$. There are no
compatible pairs when $p+q>1$. Use separate colors for different
weight pairs. This increases the largest local cost by a factor of
at most $(n+1)^2$.

On the second side choose a family of subsets $W$ of size $rn$,
$q\le r\le1$, such that every $qn$-set $Y$ lies in at least one
member. Assign each $Y$ exactly one such owner. In the copy for $W$,
use a smaller partition for $X\cap W$ and $Y$ on the coordinates of
$W$. A pair is tested only in the copy for the owner of $Y$. There
$X\cap Y=(X\cap W)\cap Y$, so the partition is exact. Use the retained
weight $yn=|X\cap W|$ and the child color as the new color. The gate
ID also contains $W$. In particular, a degree charged to one color
can include contributions from many owners.

For the moment assume all sizes are integral. Each $Y$ has
$\binom{(1-q)n}{(r-q)n}$ possible owners. Sampling inversely to
this number, up to a polynomial factor, gives a family of log-size
at most $n[h(q)-H(r,q)]+O(\ln(n+1))$. A fixed $X$ has
$\binom{pn}{yn}\binom{(1-p)n}{(r-y)n}$ possible owners of profile
$y$. Define
\[
 L=H(p,y)+H(1-p,r-y)-H(1-q,r-q).
\]
The corresponding number selected has log at most
$n[L]_++O(\ln(n+1))$, where $[x]_+=\max(x,0)$. The second degree
has no multiplicative loss for a fixed profile. The width still
pays for separate copies even if $L<0$. Appendix~\ref{app:finite}
gives simultaneous bounds and a deterministic choice of owners.

\subsection{The continuous recurrence}
The one-sided operation from Ye~\cite[Section 7]{Ye}, with the width
term added, maps a cost $U$ to
\begin{equation}\label{eq:operator}
 (R_rU)(p,q)=\max_y\{a[L]_++\theta[h(q)-H(r,q)]
                                  +rU(y/r,q/r)\},
\end{equation}
where $\max(0,p+r-1)\le y\le\min(p,r-q)$. Set the last term to
zero at $r=0$. The other operation interchanges $(p,a)$ and
$(q,b)$. A star partition names one endpoint of every pair as its
gate. The two choices give the initial cost
\[
 U_0(p,q)=\min\{aH(1-p,q)+\theta h(q),\
                bH(1-q,p)+\theta h(p)\}.
\]
Write $L_r$ for the reflected operation. For $i\ge0$ put
\[
 U_{i+1}(p,q)=\min\left\{
   \inf_{q\le r\le1}(R_r U_i)(p,q),\
   \inf_{p\le r\le1}(L_r U_i)(p,q)\right\}.
\]
The choice $r=1$ leaves the cost unchanged, so this nonnegative
sequence decreases to a limit which we denote by $F$.

For the unweighted degree bound, a step with $r$ close to one
leads to first-order inequalities in $p$ and $q$. The extra term in
\eqref{eq:operator} changes both these inequalities and the boundary
condition. At $p+q=1$ the matrix is a permutation. Each side has
degree one, but the number of gates is $\binom n{pn}$. Thus
$F(p,1-p)=\theta h(p)$.

Appendix~\ref{app:rec} solves \eqref{eq:operator} and shows that the
largest value of $F$ over types and tilts is $\ln R_\theta$.
Appendix~\ref{app:finite} turns this solution into the finite bound
\eqref{eq:block}. The key estimate uses concavity of
$F+a h(p)+b h(q)$. It permits the same integer decrement $m$ at
each step. There are at most $m$ steps, and the errors in replacing
the first-order inequalities by finite steps sum to $O(m\ln K)$.
The algorithm chooses between the two directions by pricing the
actual tables. It does not evaluate $F$.

\section{Covers for decision}\label{sec:decision}

For decision we only need a common gate for each disjoint pair. A
single cut of the coordinate set gives one gate: the left mask must
lie entirely on one side of the cut, and the right mask entirely on
the other. The question is how many such cuts to retain and how many
a mask must visit.

For this section put $h_2=h/\ln 2$ and $H_2=H/\ln 2$. A cut $W$
serves exactly the pairs with $X\subseteq W$ and $Y\subseteq W^c$.
On the layer of weights $pK,qK$, take $|W|=tK$ and write
$u=t-p$ and $v=1-t-q$. A fixed compatible pair belongs to
$\binom{(u+v)K}{uK}$ cuts. Dividing the total number of cuts and
the two incidence counts by this multiplicity gives the following
three normalized log costs, up to the rounding and covering losses in
Appendix~\ref{app:finite},
\[
 h_2(t)-H_2(u+v,u),\quad H_2(1-p,u)-H_2(u+v,u),\quad
 H_2(1-q,v)-H_2(u+v,u).
\]
The first is the width, and the other two are the degrees. All three are
nonnegative. Choose $t\in[p,1-q]$ with
\[
 H_2(1-p,u)=H_2(1-q,v)=f.
\]
The difference has opposite weak signs at the two endpoints.

\subsection{Equalizing the degrees}
We show that at fixed $f$ the width and both degrees are bounded
above by the values at a balanced cut. By symmetry take $t\ge1/2$.
If $f=0$ the degrees have exponent zero and the width has exponent
at most one. Otherwise let
\[
 x=\frac{u}{1-t},\quad y=\frac vt,\qquad
 \phi(z)=(1+z)\ln(1+z)-z\ln z,\quad
 D_0(z)=\frac{\ln(1+z)}{\ln(1+1/z)} .
\]
Then $(1-t)\phi(x)=t\phi(y)=f\ln 2$, so $x\ge y$ and $xy\le1$.
One can keep $f$ fixed as $t$ varies from $1/2$ to the chosen value.
Indeed $x\le t/(1-t)$ and $y\le(1-t)/t$ are each equivalent to
$f\le h_2(t)$, which holds throughout this interval.

Implicit differentiation gives $du/dt=D_0(x)$ and $dv/dt=-D_0(y)$.
The logarithmic derivative of $D_0(z)/z$ with respect to $\ln z$ is
\[
 \frac{z/\ln(1+z)+1/\ln(1+1/z)}{1+z}-1\ge0.
\]
Thus $D_0(z)\le z$ for $z\le1$. It follows by differentiation that
$\phi(z)/\sqrt z$ increases up to 1. This function is invariant under
$z\mapsto 1/z$, so $x\ge y$ and $xy\le1$ imply
$\phi(x)/\sqrt x\ge\phi(y)/\sqrt y$. Also $z/\phi(z)$ increases since
$\phi(z)-z\phi'(z)=\ln(1+z)$. Consequently
\[
 1\le r=\frac uv=\frac{x\phi(y)}{y\phi(x)}\le\sqrt{x/y}.
\]
For $r\ge1$, concavity gives $\ln(1+r)\le r\ln2$ and
$\ln(1+1/r)\ge(\ln2)/r$. Hence
$D_0(x)/D_0(y)\ge x/y\ge r^2\ge D_0(r)$. In particular,
\[
 (\ln2)\frac{\dd}{\dd t}H_2(u+v,u)
   =D_0(x)\ln(1+1/r)-D_0(y)\ln(1+r)\ge0 .
\]
Since $h_2(t)$ decreases, all three costs are largest at $t=1/2$
along this comparison.

There $p=q=s$. The degree exponent is
$\ell(s)=2s-h_2(s)+h_2(2s)/2$, and the width exponent is $2s$.
For $0\le\theta<1$, the maximum of $(1-\theta)\ell(s)+2\theta s$ over $[0,1/2]$ is
attained at
\[
 z=2^{-(1+\theta)/(1-\theta)},\qquad s_\theta=(1-z)/(2-z),
\]
because $\ell'(s)=1+\bit((1-2s)/(1-s))$. This gives \eqref{eq:dec}.
At $\theta=1$, the objective is $2s$, so we set $s_1=1/2$.
The maximization also proves $\ed(\theta)\ge\theta$ by comparison with $s=1/2$.
The derivative $2s_\theta-\ell(s_\theta)$ increases strictly since
$s_\theta$ increases and $\ell'(s_\theta)<2$. The endpoint derivatives
are $2/3-\bit(2/\sqrt3)$ and 1. This proves the decision part of
Corollary~\ref{cor:threshold}.

\subsection{A matching lower bound for the weighted cost}
The cut argument of Alman and Li~\cite[Appendix C]{AL} extends to
arbitrary colorings at positive width price.
We now compare the construction with arbitrary rectangle covers on
one weight layer. The lower bound concerns the weighted cost in
\eqref{eq:cost}. It does not assert a lower bound for the original
orthogonal vectors problem.

\begin{proposition}\label{prop:lower}
At tilt $1/2$, every colored cover of the $K$-bit disjointness matrix
has $\bit\cost_{1/2,\theta}\ge K(\ed(\theta)-o(1))$.
\end{proposition}
\begin{proof}
Restrict the cover to the diagonal layer of weight $sK$.
There are $n=\binom K{sK}$ masks and
$E=\binom K{2sK}\binom{2sK}{sK}$ compatible pairs. In a rectangle,
the union of the left sets is disjoint from the union of the right
sets. If its two side sizes are $x_i,y_i$, it therefore fits inside
some cut of fraction $t_i$. By concavity of $H_2(\cdot,s)$,
\[
 \sqrt{x_i y_i}
 \le 2^{K[H_2(t_i,s)+H_2(1-t_i,s)]/2}
 \le A_s=2^{K h_2(2s)/2}.
\]
For color $z$, let $E_z=\sum_{i\in z}x_i y_i$. We have
$E_z\le M_z A_s^2$ and, by Cauchy--Schwarz,
\[
 E_z\le A_s\sum_{i\in z}\sqrt{x_i y_i}
 \le A_s n\sqrt{D_{Lz}D_{Rz}}.
\]
Raise the first bound to power $\theta$, the second to $1-\theta$,
and multiply. Summing over colors gives
\[
 \cost_{1/2,\theta}\ge
 \frac{E}{(A_s^2)^\theta(A_s n)^{1-\theta}}
 =2^{K[(1-\theta)\ell(s)+2\theta s-o(1)]}.
\]
Restriction can only lower the cost.
Choose $sK=\lfloor s_\theta K\rfloor$ and take the limit.
\end{proof}
This lower bound concerns \eqref{eq:cost}. It allows arbitrary covers
but does not bound the running time of other ways to evaluate them.

\section{Uniform evaluation and the cost of preprocessing}\label{sec:uniform}
We give a single choice of parameters for all $N,d$. It avoids solving
any optimization problem over the reals during the algorithm.

Take $J\ge2$ and use \eqref{eq:blocksize} with $\xi=1/J$. For every
$j=1,\dots,J-1$ set $\theta=j/J$. For each $\tau\in\mathcal T_J$
construct the block of Theorem~\ref{thm:block}. All three exponents
in \eqref{eq:cost} have denominator dividing $J^2$. Define
\[
 W_j=\max\left\{2^{Kj/J},\ \max_{\tau\in\mathcal T_J}
                  \widehat{\cost}_{\tau,j/J}\right\}.
\]
This is rational because $J$ divides $K$. Set $W_J=2^K$, corresponding
to the dense subset transform. For each task, $e(\theta)\ge\theta$
by Section~\ref{sec:decision} or Appendix~\ref{app:rec}, and hence
\begin{equation}\label{eq:upperW}
 K^{-1}\bit W_j\le e(j/J)+1/J.
\end{equation}
Choose an index minimizing $N^{1-j/J}W_j^{d/K}$. Comparing
$N^{K(J-j)}W_j^{Jd}$ suffices. The bit lengths are polynomial in
$K,J,d$ and $\bit(N+1)$. This selection includes ties and requires
no oracle for the root in \eqref{eq:root}.

\paragraph{Cost for the chosen index.}
If $j=J$, tabulate multiplicities on the full cube and run the subset
transform. Otherwise apply Lemma~\ref{lem:prefix} with
$w=K^{-1}\bit W_j$. For either degree $D\in\{D_{Lz},D_{Rz}\}$ of a color $z$, the numerator
$\lceil J\bit D\rceil$ is the bit length of $D^J-1$, with zero assigned bit length zero.
The state in \eqref{eq:update} is an integer multiple of
$1/(2KJ^2)$. The gate identifiers and the suffix use $O(d+K)$ bits
per record, plus the state. A multiplicity fits in
$\lceil\bit(N+1)\rceil$ bits since each occurrence reaches a given
address at most once. The final count is at most $N^2$, and in decision
mode the values are bits. All local factors are zero or one.

Each round expands at most $3^K$ records per key. Deterministic
sorting and sequential merges cost a polynomial factor in the record
length and the logarithm of the number of records. Local incidence
lists can even be scanned in $2^{O(K)}\poly(J,K)$ time per key.
Padding costs fewer than $K$ coordinates. The $J(J+1)$ possible
tables and all temporary records therefore fit within the following
bound on both bit operations and bits of storage. For a polynomial
$P$ in $\bit(N+1),d,J$ the bound is
\[
 P(\bit(N+1),d,J)\left[N+
  2^{O(KJ)+17d/(2J)}\min_{1\le j\le J}
  N^{1-j/J}W_j^{d/K}\right].
\]
The term $O(KJ)$ includes the startup factor $2^{KJ/2}$, the cost of
constructing the tables, and the largest temporary expansion before
merging. One may use a multitape implementation with merge sort.
The bound makes no assumption about average hash-table access.

\begin{proof}[Proof of Theorem~\ref{thm:main}]
Both rates are convex with derivative at most one, as shown in
Section~\ref{sec:decision} and Appendix~\ref{app:threshold}.
Round an optimal $\theta$ up to the next allowed grid value, using
$1/J$ for zero. This can only decrease the power of $N$ and increases
the rate by at most $1/J$. By \eqref{eq:upperW} the minimum above is
at most $2^{2d/J}\mathcal B_e(N,d)$. Thus the total overhead in the
exponent is $O(KJ+d/J)$. With
\[
 J=\max\left(2,\left\lceil
 \left(\frac{d}{\lceil\bit(d+2)\rceil^2}\right)^{1/4}
 \right\rceil\right),\qquad K=O(J^2\log^2(2J)),
\]
this is $O(d^{3/4}\sqrt{\log(d+2)})$. All rounding in the choice of
$J$ can be done by integer comparisons.
\end{proof}

For a prescribed rational $\theta\in(0,1)$ one can instead keep this
price fixed and construct only the $J+1$ tilt tables. No comparison
of prices is needed in this case. If its denominator
is $q$, take $T=qJ$. For a fixed $0<\delta\le1$, taking
$J=\lceil 10/\delta\rceil$ suffices since $1+17/2<10$.
The resulting block length is
$(64J\lceil\bit(64J)\rceil)^2$. Its contribution to the multiplicative
constant is at most $2^{O(KJ)}\poly(q,J,K)$. Smaller tables may suffice.

For example, Appendix~\ref{app:numbers} gives limiting exponents
strictly below $1.347112997$ and $1.262479603$ at $c=3/2$.
To recover the displayed six-place bounds with a constant block
size, choose $\delta=10^{-9}$ for counting and $\delta=2\cdot10^{-7}$
for decision. Even after adding $3\delta/2$ there is strict slack
for the polynomial factors. The respective sufficient block lengths
are $6.5536\cdot10^{26}$ and $1.048576\cdot10^{22}$ bits. These
large numbers are a consequence of using a uniform error bound at
every type and tilt.

\section{Comparisons and verification}\label{sec:checks}

\subsection{Choosing an algorithm by weight}
The endpoint comparison in Table~\ref{tab:rates} leaves open a
natural question. Could one obtain the same savings by switching
between a degree bound and a subset transform separately on each
weight layer?

Consider first two lists of sets of size $sd$, where $0<s<1/2$.
One can count disjoint pairs by inclusion--exclusion over common
subsets. A trimmed transform~\cite[Theorem~1]{BHKK} need only
compute the counts for subsets that occur. At size $ud$ the
downward closure of either list contains at most
$\min\{\binom d{ud},N\binom{sd}{ud}\}$ sets. Ignoring polynomial
factors, the resulting exponent on $N$ is bounded by
\[
 T_c(s)=\max_{0\le u\le s}
  \min\{c h_2(u),\,1+c s h_2(u/s)\},
\]
with a separate linear term for reading the input.

Let $G(s)$ be the diagonal upper bound for the degree method at balanced tilt.
For decision use $G=\ell$ from Section~\ref{sec:decision}.
For counting use Ye's bound~\cite[Proposition 7.12]{Ye},
\[
 s=\frac{2x}{2x+\sinh(2x)},\qquad
 G(s)=-\bit\tanh x+s\bit(x\tanh x),\qquad x>0 .
\]
To see the parametrization, minimize the displayed expression in
$x$ at fixed $s$. Its derivative has the sign of
$s-2x/(2x+\sinh(2x))$, which increases from $s-1/2$ to $s$.
The comparison allows the balanced rate in isolation, although
the evaluation by rebalancing needs control of other tilts. The
diagonal contribution to the combined estimate is
\[
 \sup_{0<s<1/2}\min\{1+cG(s),\,\max\{1,T_c(s)\}\}.
\]
For $c=3/2$, taking $(x,u)=(0.890848,0.321714)$ gives a lower
bound of $1.3593533$ on this expression for counting. Taking
$(s,u)=(0.344449,0.293953)$ gives $1.3106573$ for decision.
Both exceed the corresponding bounds in Table~\ref{tab:rates}.
These witnesses concern the displayed estimate alone. They give no
lower bound on the time of a trimmed transform. They also leave
some comparisons unresolved. For instance, at $c=2$ the counting
witness gives only $1.5252668$, below our upper bound $1.525278$.

\subsection{What the checks establish}
The four Lean files in our accompanying artifact~\cite{artifact}
address the following questions.
\begin{enumerate}
\item \emph{Does merging preserve the answer?}
The Lean file \texttt{Merge.lean} proves Lemma~\ref{lem:correct}
for a recursive evaluator on arbitrary lists and at every depth.
It assumes the local partition or cover property at every
policy state and verifies it for two-bit examples. It bounds each
counter and proves that the unique-owner step in
Section~\ref{sec:count} preserves a partition when the projected
child tests are correct.
\item \emph{How many records can survive?}
The file \texttt{Balance.lean} proves the two cardinality bounds for
a given record encoding and interpolates after clearing rational
exponents. It bounds sums over weighted trees under explicit
arithmetic and order laws and proves the projected update inequality
in scaled integers. The interpretation of the encodings, the use of real
logarithms and the bit complexity analysis are mathematical arguments
in Sections~\ref{sec:prefix} and~\ref{sec:uniform}.
\item \emph{Which block sizes suffice?}
The file \texttt{Size.lean} derives the integer bound in
\eqref{eq:blocksize} from the error term of \eqref{eq:block}.
It checks the slack calculation and the three explicit sizes in
Sections~\ref{sec:count} and~\ref{sec:uniform}.
\item \emph{How were the decimals obtained?}
The file \texttt{Numerics.lean} checks finite inequalities for both
rates at $c=3/2$, the ten upper bounds in Table~\ref{tab:rates}
and both cutoffs in Corollary~\ref{cor:threshold}.
Appendix~\ref{app:threshold} derives the inequalities and gives
their inputs. A separate rational calculation generates the table.
\end{enumerate}
All four files were checked with Lean 4.16.0. The proofs of the
continuous recurrence and its passage to finite blocks in
Appendices~\ref{app:rec} and~\ref{app:finite} are mathematical
arguments outside Lean, and the Python evaluator is tested separately.

The executable evaluator constructs the blocks as in
Appendix~\ref{app:finite} and sorts records by their full keys. The
tests follow Figure~\ref{fig:merge} for each grid size $2\le J\le9$,
including cases that clip the tilt at either endpoint. To check that
a constructed block represents disjointness, the tests compare every
entry in 90 complete blocks of lengths up to eight with the direct
test on the two masks. They also check 504 individual one-sided steps
and two instances in which the sampling probability is strictly
below one.

A second evaluator checks the final answer on every pair of lists
obtained by picking a subset of the three-bit cube on each side.
The cube has eight vectors, so there are $2^8$ choices for each list
and $(2^8)^2=65\,536$ ordered pairs. The evaluator checks both
counting and decision against direct enumeration. These finite
checks assess the construction and evaluation on small inputs. The
exponents in Table~\ref{tab:rates} come from the proof and the
numerical certificates described above.

\paragraph{Acknowledgment.}
OpenAI's GPT-6.3 Astra assisted with the mathematical derivations,
implementation, certificate checks and preparation of the manuscript.
This work was supported in part by a grant of access to OpenAI models through the ChatGPT for Academic Researchers program.

\clearpage
\appendix
\section{The counting recurrence}\label{app:rec}
The extra width term in \eqref{eq:operator} changes both the cost of a
drop and the boundary value on the diagonal edge of the type triangle.
Here we compute the limit of that specific recurrence. The lower comparison uses the specific rules of this recurrence. We
first characterize the largest limiting cost over all input types,
then compare left and right weights at a fixed gate price. The
second step is what gives the single rate $e_{\mathrm{cnt}}(\theta)$
in the main theorem.

We use natural logarithms. Fix $a,b,\theta>0$ with $a+b+\theta=1$.
Write $A=1-b=a+\theta$ and $B=1-a=b+\theta$. The domain is
$p,q\ge0$ with $p+q\le1$. Let $U_i$ be the iterates of
Section~\ref{sec:count}, and put $U=\inf_i U_i$. We reserve $F$
for the candidate solution until we prove $U=F$.

\begin{theorem}\label{thm:rootmaximum}
For $0<C<1$ and $y>1$ put $g_C(y)=(1-y^{-1/C})^{C-1}$. The
maximum of $U$ over input types is $\ln R(A,B)$, where $R(A,B)>1$
is the unique root of
\begin{equation}\label{eq:I}
 R=\int_R^\infty [g_A(y)g_B(y)-1]\,\dd y .
\end{equation}
At fixed $\theta$ the largest value over the two weights occurs
when $a=b=(1-\theta)/2$. The maximum then equals $\ln R_\theta$
as defined by \eqref{eq:root}.
\end{theorem}

\subsection{Constructing the candidate}\label{app:candidate}
The first-order equation for a second-side drop becomes particularly
simple in the variable $W=F/a+h(p)-(A/a)h(q)$. In fact, an affine
function $W=-\ln t+Pp+Qq$ solves
$-W+pW_p+qW_q+\ln(1+e^{-W_p})=0$ whenever
$P=\ln(t/(1-t))$. We choose a one-parameter family of these planes.
Their points of tangency form line segments. The reflected family
accounts for first-side drops. The construction below makes the two
families agree to first order at the ends of the segments.

For $w\in(0,1)$ let
\[
 t=w^A,\quad v=w^B,\quad M(w)=\left(\frac{t}{1-t}\right)^a(1-v)^A,
 \qquad k=\frac{M(w)}{\int_0^w aA M(u)(1-u^A)^{-1}\,\dd u/u}.
\]
Write \(l\) for \(k\) after swapping \(a,b\) and \(A,B\). Define \[
 X=t(1-v)/k,\quad Y=v(1-t)/l,\quad
 q_* = X/(v+X),\quad p_*=Y/(t+Y).
\] As \(w\) varies, the following pairs of segments sweep the triangle
once. Their equations are
\[
 \begin{aligned}
 1-p&=t(1-q)+kq, & 0&\le q\le q_*,\\
 1-q&=v(1-p)+lp, & 0&\le p\le p_*.
 \end{aligned}
\]
On the first segment define $F$ by
\begin{equation}\label{eq:plane}
 \begin{aligned}
 W&=F/a+h(p)-(A/a)h(q)=-\ln t+Pp+Qq,\\
 P&=\ln\frac{t}{1-t},\qquad Q=\ln t+\frac A a\ln(1-v)-\frac1a\ln k .
 \end{aligned}
\end{equation}
On the second use the reflected expression, interchanging \((p,a,A)\)
and \((q,b,B)\), and call the corresponding transformed function
\(Z=F/b+h(q)-(B/b)h(p)\).

\subsection{Geometry, regularity and boundary
values}\label{geometry-regularity-and-boundary-values}

With a dot denoting \(d/d\ln w\), \[
 \dot k/k= aA(1-k)/(1-t)-AB v/(1-v).
\] Since \(\dot M/M=aA/(1-t)-AB v/(1-v)\), the denominator
of \(k\) exceeds \(M\). Thus \(0<k<1\). At \(w\downarrow0\),
\(M\sim w^{aA}\) and integrating the difference gives \(1-k=O(v)\). At
\(w\uparrow1\), \(M\) is asymptotic to a positive constant times
\((1-w)^\theta\), and the denominator converges to a finite positive
limit since \(\theta>0\). Thus \(k\) is also asymptotic to a positive
constant times \((1-w)^\theta\). The reflected statements hold for
\(l\).

Set \(C=AB-aAt/(1-t)-bBv/(1-v)\). Then \[
 \dot X=CX+aAt(1-v)/(1-t),\qquad
 \dot Y=CY+bBv(1-t)/(1-v).
\] The difference \(X-Y-(t-v)\) solves \(\dot D=CD\) and is
\(O(tv)=O(w^{A+B})\) at zero. Since every nonzero solution has order
\(w^{AB}\) there and \(A+B>AB\), the difference vanishes identically.
Hence the segments join at \((p_*,q_*)\) with \(S=v+X=t+Y\),
\(1-p_*=t/S\) and \(1-q_*=v/S\). To see that the join lies strictly
inside the triangle, \(E=t-X=v-Y\) satisfies \[
 \dot E=CE+tv\left(\frac{aA}{1-t}+\frac{bB}{1-v}\right).
\] As \(E=O(w^{A+B})\) near zero, variation of constants gives \(E>0\)
and \(1-p_*-q_*=E/S>0\).

For each fixed \(w\), every ray \(p/q=\gamma>0\)
intersects the union of the two segments at exactly one point.
Indeed, along the first segment, \(p/q\) decreases strictly
from infinity to \(p_*/q_*\) as \(q\) increases.
By symmetry, the second segment covers the ratios
from \(p_*/q_*\) down to zero.
At fixed \(q\le q_*\), the derivative of \(p\) with respect to \(\ln w\) is \[
 -At(1-q)-q\dot k\le-At(1-q)+ABqkv/(1-v)\le-aAt(1-q)<0.
\] Substituting \(p=\gamma q\) gives \((\gamma-t+k)q=1-t\), so
\(\gamma-t+k>0\). Along the ray we therefore have
\((\gamma-t+k)\dot q=-At(1-q)-q\dot k<0\).
The radius decreases strictly, and the same holds on the reflected
segment. At a join both formulas for the radius agree
and locally have strictly negative derivatives. A continuous selection
of these two decreasing functions is decreasing, as one sees by
comparing its values on either side of a crossing. The radii tend to the
sloping edge as \(w\downarrow0\), and to zero as \(w\uparrow1\) since
\(p_*,q_*=O((1-w)^{1-\theta})\). This proves unique coverage.

At fixed \(p,q\) the derivative of the affine expression in \eqref{eq:plane} with
respect to \(\ln w\) is \[
 \frac{A}{1-t}\,[p-(1-t)(1-q)-(1-k)q].
\] This vanishes on the segment, so \(W_p=P\), \(W_q=Q\). At the join
equation~\eqref{eq:plane} gives \[
 F_p=a\ln(v/l),\qquad F_q=b\ln(t/k),\qquad
 F-pF_p-qF_q=-A\ln v+\theta\ln S .
\] These quantities coincide with their reflected expressions by
\(A\ln v=B\ln t\). Each side has a smooth local extension at the join by
the strict derivative bound. Thus \(F\) is continuously differentiable
in the interior.

At \(q=0\), \(p=1-t\) on the first segment and \(F=0\). As
\(w\downarrow0\), \(0\le1-p-q\le t\) on that segment, so the coefficient
of \(\ln t\) in \(W\) removes its singularity. In the limit
\(F=\theta h(p)\) on \(p+q=1\). At \(w\uparrow1\),
\(p,q=O((1-w)^{1-\theta})\) on the first segment, so the logarithmic terms tend to zero. The second segment is
symmetric. Thus \(F\) is continuous up to the entire boundary and agrees
there with \(U_0\).

\subsection{Comparison with all finite one-sided
steps}\label{comparison-with-all-finite-one-sided-steps}

The transformations satisfy \[
 Z=(a/b)W-(h(p)-h(q))/b.
\] Define \(J(W)=-W+pW_p+qW_q+\ln(1+e^{-W_p})\) and
\(J'(Z)=-Z+pZ_p+qZ_q+\ln(1+e^{-Z_q})\). On the first segment \(J(W)=0\),
while \[
 \exp J'(Z)=\frac{t^{a/b}\left[(1-q)^{1/b}+e^{-aQ/b}q^{1/b}\right]}{(1-p)^{1/b}}\ge1.
\] This follows from H\"older's inequality for \(1-p=t(1-q)+kq\) with exponents \(1/b,1/A\) and
dual identity \(t^{1/A}+k^{1/A}e^{aQ/A}=t^{a/A}\). Symmetry gives both
nonnegative increments everywhere.

For a finite second-side drop \(p=y+(1-r)u\) the entropy identity \[
 L=h(q)-H(r,q)-h(p)+H(r,y)+(1-r)h(u)
\] shows that the unclipped cost with child \(F\), less
\(F(p,q)\), equals \begin{equation}\label{eq:drop}
 a\left[rW(y/r,q/r)+(1-r)h(u)-W(p,q)\right]. \end{equation} For every \(r\) some feasible choice of \(y\) makes \eqref{eq:drop} nonnegative.
To see this, continuously remove mass \(m\) until \(1-r\), with
\(P(0)=p\) and \[
 P'(m)=-u(m),\qquad
 u(m)=\left[1+\exp W_p(P(m)/(1-m),q/(1-m))\right]^{-1}.
\] This continuous and bounded interior vector field admits a solution
until a boundary or the target. The derivative of
\((1-m)W(P(m)/(1-m),q/(1-m))+\int_0^m h(u(s))ds\) is \(J(W)\ge0\). At
\(P=0\) continue with \(u=0\), giving derivative
\(-(A/a)\ln(1-q/(1-m))\ge0\). On \(P+q=1-m\) use \(u=1\) and the
transformed boundary value \(W=0\). When \(q=0\) take \(u=p\)
throughout. By continuity and Jensen's inequality applied to the average
removed density, \eqref{eq:drop} follows with \(y=P(1-r)\). The construction gives
\(0\le y\le r-q\) and \(0\le p-y\le1-r\). Taking \(r=q\) proves
\(F\le aH(1-p,q)+\theta h(q)\) and reflection proves the other leaf
bound. By induction \(F\le U\).

The upper comparison uses compactness. The iterates \(U_i\) are nonnegative, bounded, and
decreasing since \(r=1\) is available. They are upper semicontinuous by
induction. Parameterize \(r=q+\lambda(1-q)\) with \(\lambda\in[0,1]\)
fixed. The feasible interval for \(y\) has continuous endpoints, the
scaled bounded child term extends with value zero at \(r=0\), and
maximizing an upper semicontinuous function over these compact intervals
preserves upper semicontinuity. Infima preserve it as well. For each
fixed input and \(r\), maxima commute with a decreasing limit of upper
semicontinuous functions on the compact profile interval, by nested
closed superlevel sets. Thus \(U\le R_r U\) and the analogous reflected
inequality hold for every allowed step.

At an interior point, take \(r=1-\varepsilon\) and
\(y=p-\varepsilon u\). For small enough \(\varepsilon\) every
\(u\in[0,1]\) is feasible. The unclipped increment maximized over \(u\)
is \(a\varepsilon J(W)+o(\varepsilon)\) by \eqref{eq:drop} and the binary entropy
variational identity. The remainder is uniform in \(u\) by continuous
differentiability locally. The clipping branch discards \(aL\) but still
pays the width charge, whose first-order coefficient is
\(-\theta\ln(1-q)\). The remaining coefficient is affine in \(u\) and
has endpoint values \[
 -F+pF_p+qF_q-\theta\ln(1-q)
 =a\ln\frac{t(1-q)}{1-p},
\] \[
 -F+pF_p+qF_q-F_p-\theta\ln(1-q)
 =a\ln\frac{(1-t)(1-q)}p.
\] Both are nonpositive on the first segment by \(0<k<1\). This gives
\(R_{1-\varepsilon}F\le F+o(\varepsilon)\) there and the analogous
first-side estimate on the second segment. If \(U-F\) had a positive
maximum \(m\), upper semicontinuity and the boundary values put it at an
interior point. Applying the appropriate step at that point gives
\(m\le(1-\varepsilon)m+o(\varepsilon)\), a contradiction. This proves \(U=F\), hence \(F\ge0\).

\subsection{Maximization over types}\label{maximization-over-types}

An interior stationary point on the first segment has
\(F_p=a\ln(tp/((1-t)(1-p)))=0\). Thus \(p=1-t\) and \(k=t\). Then
\(F_q=0\) gives \(q=1-v\), so the point is the join with \(S=1\) and
\(l=v\). The converse follows from the join derivatives. The stationary value is \(-AB\ln w\). The argument is symmetric on the other
segment.

Let \(z=w^{AB}\) and \(D=D(z)=1-v-X=(1-v)(1-t/k)\). It is positive near zero
and negative near one by the endpoint estimates for \(k\). Direct
differentiation gives \[
 \frac{dD}{d\ln z}=(1-f)D-1,\qquad
 f=\frac aB\frac{t}{1-t}+\frac bA\frac{v}{1-v}.
\] Here \(t=z^{1/B}\) and \(v=z^{1/A}\). Put
\(P_0(z)=(1-z^{1/B})^{-a}(1-z^{1/A})^{-b}\), so \(d\ln P_0/d\ln z=f\).
Since \(t,v=o(z)\), we have \(D(z)P_0(z)=1+o(z)\) at zero. Integration gives \[
 \frac{D(z)P_0(z)}{z}=\frac1z-\int_0^z\frac{P_0(x)-1}{x^2}\,dx.
\] The right side is strictly decreasing. Therefore there is exactly one
stationary parameter. At its zero the substitution \(y=1/x\) gives \eqref{eq:I}
with \(R=1/z\). The stationary point exists in the interior by the
geometry proved above. The remaining possible maximum is \(\theta\ln 2\)
on the boundary.

\subsection{Maximization over the two tilt
weights}\label{maximization-over-the-two-tilt-weights}

Write \(I(R;A,B)\) for the integral in \eqref{eq:I} and assume \(A>B\) while
holding \(A+B=1+\theta\) fixed. For \(C\in(0,1)\) abbreviate \[
 r_C=y^{-1/C},\quad G_C(y)=(y^{1/C}-1)^C,\qquad
 f_C=\frac{(1-C)r_C}{C(1-r_C)}.
\] Direct differentiation gives \(\partial_y G_C=g_C\),
\(\partial_C G_C=-y g_C h(r_C)\), and \(y\partial_y\ln g_C=-f_C\).
Integrating by parts in the directional derivative \(dA=-dB=1\) yields
\begin{equation}\label{eq:parts}
 \frac{dI}{dA}= Rg_A(R)g_B(R)\,[h(r_A(R))-h(r_B(R))]
 +\int_R^\infty g_Ag_B\,[f_A h(r_B)-f_B h(r_A)]\,dy. \end{equation} Differentiation and the vanishing endpoint at infinity are justified
locally in \(A,B\) by the decay \(O(y^{-1/C_0}\ln y)\) for the
differentiated integrands, with \(\max(A,B)<C_0<1\), and by
\(y g_C h(r_C)\to0\).

The integral is nonpositive. To see this, let \[
 K(z)=\frac{h(e^{-z})(e^z-1)}{z^2}
 =\frac{1-e^{-z}}z+
 \left(\frac{1-e^{-z}}z\right)^2
 \sum_{n\ge1}\frac{e^{-(n-1)z}}n.
\] All terms are nonnegative and decreasing on \(z>0\). Then \[
 \frac{f_C}{h(r_C)}=\frac{C(1-C)}{(\ln y)^2 K((\ln y)/C)}.
\] Because \(A>B\) and \(A+B\ge1\), \(A(1-A)\le B(1-B)\) and
\(K((\ln y)/A)\ge K((\ln y)/B)\). This proves the sign.

At the root, \(r_A(R)+r_B(R)=v+t>1\) by strict feasibility of the
stationary point \((1-t,1-v)\). Since \(r_A>r_B\), the boundary term in
\eqref{eq:parts} is strictly negative by symmetry and strict concavity of \(h\). Thus
\(I\) decreases with \(A\) at the root when \(R\) is held fixed. Since
\(\partial_R(I-R)=-g_A(R)g_B(R)<0\), implicit differentiation gives
\(dR/dA<0\). Symmetry places the largest root at \(A=B\).

To compare with the boundary, fix \(R_0=2^\theta\). Both
\(r_A(R_0),r_B(R_0)>1/2\) for admissible interior tilts. Equation \eqref{eq:parts}
again shows strict decrease in \(A>B\) at this fixed cutoff. As
\(A\uparrow1\), \(B\downarrow\theta\), \[
 I(R_0;A,B)=2R_0-G_A(R_0)-G_B(R_0)+
 \int_{R_0}^\infty (g_A-1)(g_B-1)\,dy\ \longrightarrow\ R_0.
\] Here the primitive \(G_C(y)-y\) tends to zero at infinity for each
\(C<1\), \(G_A(R_0)\to R_0-1\), and \(G_B(R_0)\to1\). The product
integral vanishes by dominated convergence, using \(g_A-1\) uniformly
bounded on \(y\ge R_0>1\) near \(A=1\) and \(g_B-1=O(y^{-1/C_0})\) for
some \(\theta<C_0<1\). Thus the root for every interior tilt is strictly
greater than \(2^\theta\). This excludes any larger boundary maximum. If
\(a=0\) or \(b=0\), the leaf bound already gives at most \(\theta\ln2\),
so these endpoint tilts cannot increase the supremum.

This proves Theorem~\ref{thm:rootmaximum}. The case $\theta=0$
follows at the level of the scalar root by continuity, as shown in
Appendix~\ref{app:threshold}. We need no endpoint construction for
the uniform algorithm.

\section{Finite blocks and deterministic construction}\label{app:finite}
We prove Theorem~\ref{thm:block}. Write $K=m^2$ for the block length,
where $m\ge2$ is an integer. We use natural logarithms until converting
the final estimate to bits.

\subsection{A concave function}
Put $a=(1-\theta)\tau$, $b=(1-\theta)(1-\tau)$, $A=a+\theta$
and $B=b+\theta$. In counting, an endpoint tilt permits a star
of weighted log-cost at most $\theta K\ln 2$, so suppose $a,b>0$.
For the potential $F$ of Appendix~\ref{app:rec} the function
\[
 G(p,q)=F(p,q)+a h(p)+b h(q)
\]
is concave. To see this, on the first branch we have $G=aW+h(q)$.
Differentiating $W_p$ and $W_q$ in $\ln w$ gives
$A(1,k-t)/(1-t)$. Implicit differentiation of
$1-p=t(1-q)+kq$ gives $(\ln w)_q=(k-t)(\ln w)_p$.
Consequently
\[
 \nabla^2 W=\frac{A}{1-t}(\ln w)_p
 \begin{pmatrix}1\\k-t\end{pmatrix}
 \begin{pmatrix}1&k-t\end{pmatrix}\preceq0
\]
because $p$ decreases strictly in $\ln w$ at fixed $q$.
The reflected argument applies on the second branch.
At a join both derivative signs remain strict for the local
extensions, and the gradients agree. On any line the directional
derivative is locally a continuous selection of two nonincreasing
functions, hence nonincreasing. Indeed, when the selected functions
differ at the ends of an interval, they agree somewhere in between.
Continuity extends concavity to the closed triangle.

\subsection{Removing an integer number of coordinates}
For a subproblem with $n$ coordinates and weights $P,Q$, write
$\mathcal F=nF(P/n,Q/n)$ and $\mathcal G=nG(P/n,Q/n)$.
Stop and use a star if $P+Q=n$ or $\min(P,Q)\le2m$.
On the sloping edge the star costs at most $\mathcal F$.
In the second case name the vectors on the lighter side. For
example, if $P\le2m$, its cost is at most
$bH(n-Q,P)+\theta H(n,P)\le H(n,P)\le2m(1+\ln K)$.
Here $\mathcal F\ge0$.

Otherwise, on the first branch, retain $n-m$ positions on the
second side. The child weights are $P-j,Q$ for some
$0\le j\le m$. Use the reflected operation on the second branch. When a
child is on the sloping edge we use its boundary value in the same
calculation.
Each of the four counts $C=P,n-P,Q,n-Q$ decreases by some
$\Delta_C\in[0,m]$ and starts above $2m$. The four entries are counted with multiplicity. For a function $V$ of
$(n,P,Q)$, write $[V]$ for its child value minus its parent value,
and let $H_P=H(n,P)$ and $H_Q=H(n,Q)$.
The entropy charge plus the child potential minus the parent
potential is the maximum of
\[
 [\mathcal G]-[H_Q]+aH(m,j),\qquad
 [\mathcal G]-a[H_P]-B[H_Q].
\]
The first expression follows from the unclipped entropy identity,
the second from the width charge alone. The first-order parts of
both are nonpositive. In fact, upon scaling $m,j$ by the same
factor the first derivative of the first expression is bounded
by $amJ(W)=0$. For the second expression the derivative divided
by $m$ is affine in $j/m$ with the two nonpositive endpoint
values computed in Appendix~\ref{app:rec}.

Concavity of $G$ makes its perspective $\mathcal G$ concave, so
it contributes no positive remainder. Write
$-H_P=P\ln P+(n-P)\ln(n-P)-n\ln n$ and likewise for $Q$.
The last term is concave. The Taylor remainder of $C\ln C$
under a decrement $\Delta_C$ is at most
$\Delta_C^2/(2(C-\Delta_C))\le\Delta_C^2/C$.
Thus for either expression the excess is at most
\[
  m\sum_C\frac{\Delta_C}{C}
  \le m\sum_C\ln\frac{C}{C-\Delta_C}.
\]
The same estimate holds on the reflected branch. Along any
path the sum telescopes to at most $4m\ln K$ since each final
count is at least one if a step has occurred.

\subsection{Finite covering losses}
For the first branch, include every $(n-m)$-set independently
with probability $\min(1,8n/D)$, where $D=\binom{n-Q}m$.
The probability that some second-side vector has no owner is at
most $2^n e^{-8n}$. For the number $Z$ of selected sets from any
fixed class, $\mathbb E e^Z\le e^{2\mathbb EZ}$. Hence
$Z\le2\mathbb EZ+4n$ except with probability $e^{-4n}$.
Apply this to the whole family and to every first-side vector
and profile. The union bound is
\[
 2^n e^{-8n}+(1+(n+1)2^n)e^{-4n}<1.
\]
There is therefore a choice with all these properties. A class
of size $C_0$ contributes at most $20n\max(1,C_0/D)$ records.
Here $C_0=\binom nm$ for width, and
$C_0=\binom Pj\binom{n-P}{m-j}$ for the first degree.
Use $e^{H(N,r)}/(N+1)\le\binom Nr\le e^{H(N,r)}$.
As the sum of the prices on width and the first degree is at
most one, the additional cost, including the $m+1$ profiles,
is at most $\ln(20n(n+1)(m+1))$ per step.

More explicitly, let $D_j$ bound the number of selected buckets
incident to a fixed first-side input at profile $j$, and let $W_0$
be the number of selected buckets. If the chosen children have costs
$C_j$, the cost of this candidate is at most
$\sum_j D_j^a W_0^\theta C_j$, omitting unused profiles.
The reflected inequality has exponent $b$. This bound holds for any
child of the specified cost, even when replacing a child changes the
individual incidences.

There are at most $m$ steps per path. Replacing each profile
sum by the largest term times its number of terms, and including
all initial type pairs, bounds the excess over $Ke(\theta)\ln2$
by
\[
 4m\ln K+2m(1+\ln K)
 +m\ln(20K(K+1)(m+1))+2\ln(K+1)
 \le m[10\ln(K+1)+5].
\]
This leaves room for the rounding of the costs below.

\subsection{Rounding the cuts for decision}
Round the equalizing cut size to a feasible integer within one.
In each entropy $H(N,r)$ in the width and degree estimates,
$N$ stays fixed and $r$ changes by at most one. Concavity and
symmetry give a change at most $H(N,1)\le1+\ln K$ if $N\ge2$.
For $N=1$ use $\ln 2$, and for $N=0$ the change is zero. Each estimate contains two such terms.
Sample cuts with probability $\min(1,8K/D)$ where $D$ is the
number of cuts through a given compatible pair. As above all
pairs are covered and the two degrees and width are bounded
simultaneously since
$3^K e^{-8K}+(2\cdot 2^K+1)e^{-4K}<1$.
The excess including type pairs is at most
$2(1+\ln K)+\ln(20K(K+1))+2\ln(K+1)\le6\ln(K+1)+5$.
This gives the same block-size bound.

\subsection{Deterministic preprocessing}
The same block bound permits preprocessing in
$|\mathcal T_J|\,2^{O(K)}\operatorname{poly}(T,K,J)$ bit operations.
Here $T$ is a common denominator of the finite prices and $J$ controls the tilt grid and the precision of the updates.
For a sampled family replace the probabilistic test by the sum of
the indicators of uncovered objects and, for each count $Z_i$ of
mean $\mu_i$, the term
$2^{Z_i-\lceil2\mu_i+4n\rceil}$. This sum has expectation less
than one since $\mathbb E 2^{Z_i}\le e^{\mu_i}$ and $2\ln2>1$, and the two union
bounds above still hold with $2^{-4n}$ in place of $e^{-4n}$.
Here $n=K$ in the decision construction. Fix each membership bit
to keep the conditional expectation from increasing. If the
sampling probability is one, take the whole family. The final sum
is less than one, so all required objects are covered and
$Z_i<2\mu_i+4n$ for every class. For probability $\pi<1$, with $s$
members already selected and $r$ unexamined in a class, use
$2^{s-\lceil2\mu_i+4n\rceil}(1+\pi)^r$ for its conditional moment.
An unserved object's failure probability is $(1-\pi)^r$ for $r$
unexamined choices. These rational numbers have a common denominator
of $O(n2^n)$ bits, since $r\le2^n$ and $\pi$ has denominator
at most $2^n$. There are $2^{O(n)}$ choices and constraints.

For counting build the tables in increasing order of dimension
$n=K-im$, for all weight pairs. At each interior state try both
directions with the fixed decrement $m$, using the previously
selected child tables. At a stopping state try both stars. Stars
may also be tried at interior states, and endpoint tilts may use
them alone. For decision try all feasible integer cut sizes. Keep
a candidate of minimum computed cost, rounding each nonempty
summand upward to a multiple of $1/8$ by integer $T$th roots.
Each summand is at least one, so the rounded cost of the selected table is at most $9/8$
times the cost of any candidate. Induction uses the candidate in
the direction specified by the analytical proof. Hence the
additional log-cost along a path is at most
$(m+1)\ln(9/8)\le3m/16$, within the bound since
$5+3/16<8\ln 2$. This avoids having to locate a characteristic
to any prescribed precision. The tables contain at most $3^n$
gates per partition, or at most $2^n$ cuts per decision layer.
Delete redundant cover gates if needed. All rectangle incidences
can be listed, checked and priced within the stated time bound.

The root computation for one summand takes the ceiling of the
integer $T$th root of $8^T D_L^{Ta}D_R^{Tb}M^{T\theta}$.
All operands have $O(KT)$ bits, and binary search uses
$\poly(K,T)$ bit operations. The resulting tables prove
Theorem~\ref{thm:block}.

\section{Convexity and the counting threshold}\label{app:threshold}

Let $e(\theta)=\log_2R$ be the counting rate. We show that $e$ is
strictly convex on $[0,1]$. We use the diagonal of the solution in Appendix~\ref{app:rec}.

First take $0<\theta<1$ and set $a=b=(1-\theta)/2$. Write
$G_\theta(s)=F(s,s)$ for $0\le s\le 1/2$, in natural units. The two
segments meet on the diagonal. Symmetry gives
$F_p(s,s)=F_q(s,s)=G_\theta'(s)/2$ in the interior.
Substituting into $aJ(W)=0$ gives
\[
 G_\theta(s)
 =sG_\theta'(s)-\theta\ln(1-s)
 +\max_{0\le u\le 1}
 \left\{a[h(u)-u h'(s)]-\tfrac12 uG_\theta'(s)\right\}.
\]
Here we used $h(s)-s h'(s)=-\ln(1-s)$ and
$\ln(1+e^{-v})=\max_u\{h(u)-uv\}$. For fixed $s$ the right side,
regarded as a function of $(\theta,G_\theta'(s))$, is a maximum
of affine functions and hence convex.

Take $\theta=\alpha\theta_1+(1-\alpha)\theta_2$ and put
$B=\alpha G_{\theta_1}+(1-\alpha)G_{\theta_2}$, with $0<\alpha<1$.
By convexity, $B$ is at least the displayed right side with
$G_\theta'$ replaced by $B'$. Also $B$ and $G_\theta$ have the same
endpoint values, $0$ and $\theta\ln 2$. At any positive maximum of
$G_\theta-B$ the two derivatives would agree, contradicting the
inequality for $B$. Thus $G_\theta(s)$ is convex in $\theta$.
The maximum of $F$ for these symmetric weights occurs on the diagonal,
so $e(\theta)=\max_s G_\theta(s)/\ln 2$ is convex.

\subsection{Strictness and endpoint slopes}
To prove strictness and compute the endpoint derivatives, write
$\lambda=(1-\theta)/2$, $m=1-\lambda$ and $x=R^{-1/m}=e^{-t}$.
The binomial expansion in the root integral gives
\[
 \sum_{j=1}^{\infty} c_j(\lambda)x^j=1,\qquad
 c_1=2m,\qquad c_j=\frac{m}{j-m}
                  \prod_{i=1}^j\frac{i-1+2\lambda}{i}\quad(j\ge 2).
\]
All terms are nonnegative, so we may integrate term by term.
The expression for $c_1$ cancels a removable singularity at
$\lambda=0$. This series is analytic near every point with
$0\le\lambda\le 1/2$ and $0<x<1$. Indeed, on a sufficiently small
complex neighborhood of the parameter interval, the coefficients
are bounded by a polynomial in $j$, since
$\prod_{i=1}^j|1+(2\lambda-1)/i|\le\exp(|2\lambda-1|\sum_{i=1}^j1/i)$.
At each real root the derivative in $x$ is positive. The endpoint
equations have roots $x=1/2$ at $\lambda=0$ and $x=D^{-2}$ at
$\lambda=1/2$, where $D\tanh D=1$. The implicit function theorem
therefore gives a real analytic continuation of the rate across
both endpoints.

With primes on $t$ and $c_j$ denoting derivatives in $\lambda$,
\[
 t'=\frac{\sum_{j\ge 1} c_j' x^j}{\sum_{j\ge 1} j c_j x^j},
 \qquad e'(\theta)=\frac{t-mt'}{2\ln 2}.
\]
At $\lambda=0$ we have $c_1'=-2$ and $c_j'=2/[j(j-1)]$ for $j\ge2$.
As $\sum_{j\ge2}x^j/[j(j-1)]=x+(1-x)\ln(1-x)$, this gives
$t'=-\ln 2$ and $e'(1)=1$. Since $e(1)=1$ and $e(0)>0$, the function
cannot be affine. A convex function that is not strictly convex
is affine on some nontrivial interval, which analyticity now excludes.

At $\lambda=1/2$ let $H_j=\sum_{i=1}^j 1/i$. Direct differentiation
gives
\[
 c_j=\frac1{2j-1},\qquad c_j'=\frac{2(H_j-1-1/(2j-1))}{2j-1}.
\]
Here $\sum_{j\ge1}j c_j x^j=1/[2(1-x)]$ by the root equation.
Consequently
\[
 e'(0)=\frac{-\ln x-(1-x)\sum_{j\ge1}c_j' x^j}{2\ln 2}.
\]
For $j\ge2$, $0<c_j'<2$. Thus the error from truncating this last
series at $n$ is at most $2x^{n+1}/(1-x)$. With $n=164$,
\texttt{endpoint.py} checks by rational arithmetic that
\[
 2.01171881786664637693 < c_* =1/e'(0)
 < 2.01171881786664637727.
\]
The rational inputs are given below. The interval calculation in
\texttt{convexity.py} gives a separate check on the sign of the
second derivative. The argument above establishes convexity
independently of that calculation.

The function $1-\theta+c e(\theta)$ has its unique minimum in the
interior exactly when $1<c<c_*$. For $c\le1$ its minimum is at
$\theta=1$, and for $c\ge c_*$ it is at $\theta=0$. These conclusions
refer to the common price used in the scalar bound.

\subsection{Rational certificates}\label{app:numbers}
The checks use the following enclosures. For $b_j=c_j x^j$,
\[
 \frac{b_{j+1}}{b_j}
 = x\,\frac{j+1-\theta}{j+1}\frac{j-m}{j+1-m}<x
 \qquad(0\le\theta<1).
\]
Hence the sum through $n-1$ plus $b_n/(1-x)$ is an upper
bound. To enclose $\ln y$ for $1\le y\le3$, put $r=(y-1)/(y+1)$
and use
\[
 0\le\ln y-2\sum_{i=0}^{35}\frac{r^{2i+1}}{2i+1}
 \le \frac{2r^{73}}{73(1-r^2)}.
\]
Both estimates follow by summing geometric tails.

For $\theta=\priceCount$, take $x_0=61735567592451/10^{14}$.
The upper bound with $n=92$ is less than one. Since the series
increases in $x$, the root exceeds $x_0$. Thus
$\ec(\theta)<m\bit(1/x_0)<0.4750753305$.
For $\theta=\priceDec$, put $z_0=27336716231370/10^{14}$.
The comparison $2^{6517}z_0^{3483}>1$ bounds
$2^{-(1+\theta)/(1-\theta)}$ from above. Substituting $z_0$ in
\eqref{eq:dec} gives $\ed(\theta)<0.3772530683$.
Keeping the full rational bounds until the last operation gives
\[
 \begin{aligned}
 1-\priceCount+\tfrac32\ec(\priceCount)&<1.347112997,\\
 1-\priceDec+\tfrac32\ed(\priceDec)&<1.262479603 .
 \end{aligned}
\]
The two sets of table inequalities use $n=142$ for counting and an
integer power comparison for each decision price. All the rational
arguments are listed in \texttt{Numerics.lean}.

For the counting derivative at zero the root bracket is
\[
 0.694816538053796613561489<x<0.694816538053796613579007 .
\]
Use $n=164$ to verify the two signs. In the derivative sum, separate
$-2x$ from the positive terms and bound their tail as above.
For decision, $e'(0)=\tfrac12\bit 3-\tfrac13$ needs only the
logarithm enclosure. The Lean kernel checks the resulting integer
comparisons by reduction. The series identities and the tail
estimates explain why those comparisons suffice.

\clearpage
\section{The two degree bounds of Alman and Li}\label{app:baselines}
For completeness we give the calculation leading to the two rounded
bases in~\cite{AL}. This also describes the checks in
\texttt{alman\_li.py}.

\paragraph{Counting.}
In the two-bit partition of Section~\ref{sec:prefix} the left
degrees in mask order $00,01,10,11$ are $(2,2,2,1)$, and the right
degrees are $(1,2,2,1)$. Under independent bits with probability
$p$ of one, put $q=1-p$. The expected log degrees in bits are
$q^2+2pq$ and $2pq$. Tensor the partition with its transpose.
Each side now has expected log degree
\[
 q^2+4pq=4/3-3(q-2/3)^2\le4/3
\]
on four coordinates.

For $k$ divisible by four take $k/4$ independent blocks. Fix
$\zeta>0$. Call a mask good on its side if its log degree is
at most $(1/3+\zeta)k$. Each four-bit contribution is in $[0,2]$,
so Hoeffding's inequality bounds the failure probability by
$\exp(-2\zeta^2 k)$. Given a mask of weight $pk$, condition on
this weight in the independent-bit calculation. It is a binomial
mode with probability at least $1/(k+1)$. Hence a uniform coordinate
permutation of the given mask fails with probability at most
$(k+1)\exp(-2\zeta^2k)$.

Apply the same permutation to both sides. With $r$ independent
permutations, the probability that some pair has no jointly good
trial is bounded by
\[
 4^k\big[2(k+1)\exp(-2\zeta^2 k)\big]^r<1
\]
for $r>\ln(4)/(2\zeta^2)$ and sufficiently large $k$.
Select the first jointly good trial for each pair. Each preceding
failure has two disjoint rectangular cases, left bad, or left good
and right bad. A specified sequence of failures followed by joint
success therefore restricts the selected trial to a rectangle.
There are fewer than $2^r$ such histories. Restricting each copy of
the partition accordingly gives degree at most
$2^{r+(1/3+\zeta)k}$. At fixed slack we can find the permutations
by finite search, then list incidences in tensor powers. Since
$1.26^3>2$, we may absorb the slack and the polynomial cost in $d$
within the rounded base.

\paragraph{Decision.}
At $\theta=0$, the balanced cut in Section~\ref{sec:decision}
has maximum rate $\ell(1/3)=\bit(2/\sqrt3)$. The same cuts bound
both degrees. One may give each weight pair its own color and sum
over the polynomially many weight pairs, using the rounding losses
of Appendix~\ref{app:finite}. The reverse inequality follows from
Proposition~\ref{prop:lower} with a single color.
Here $1.155^2>4/3$ gives room for the slack.
These arguments recover the deterministic estimates
$O^*(N\,1.26^d)$ for counting and $O^*(N\,1.155^d)$ for decision.

\end{document}